\documentclass[pdflatex,sn-basic,Numbered,onecolumn]{sn-jnl}
\usepackage{graphicx}
\usepackage{amsmath}
\usepackage{amssymb}
\usepackage{booktabs,tabularx}
\usepackage{float}
\usepackage{placeins}
\usepackage[font=small,labelfont=bf,labelsep=none,skip=3pt]{caption}
\DeclareCaptionLabelSeparator{bar}{\space\textbar{}\space}
\hypersetup{colorlinks=true,linkcolor=blue,citecolor=blue,urlcolor=blue,bookmarksdepth=2}
\usepackage{xurl}
\usepackage{etoolbox}
\makeatletter
\patchcmd{\@maketitle}{\vskip21pt}{\vskip10pt}{}{}
\patchcmd{\@maketitle}{\vskip20pt}{\vskip12pt}{}{}
\patchcmd{\@maketitle}{\vskip20pt}{\vskip12pt}{}{}
\patchcmd{\@maketitle}{\vskip24pt}{\vskip12pt}{}{}
\patchcmd{\@maketitle}{\vskip24pt}{\vskip12pt}{}{}
\patchcmd{\@maketitle}{\vskip36pt}{\vskip18pt}{}{}
\makeatother
\begin{document}
\title{Hidden patterns of urban bike-sharing across cities}
\author[1,2,3]{\fnm{Hanbo} \sur{Zhang}}
\author*[1,2,3]{\fnm{Bo} \sur{Yang}}\email{yangbo@kust.edu.cn}
\affil[1]{\orgdiv{Data Science Research Center}, \orgname{Kunming University of Science and Technology}, \orgaddress{\city{Kunming}, \postcode{650500}, \country{China}}}
\affil[2]{\orgdiv{Faculty of Science}, \orgname{Kunming University of Science and Technology}, \orgaddress{\city{Kunming}, \postcode{650500}, \country{China}}}
\affil[3]{\orgdiv{Yunnan Key Laboratory of Complex Systems and Brain-Inspired Intelligence}, \orgname{Kunming University of Science and Technology}, \orgaddress{\city{Kunming}, \postcode{650500}, \country{China}}}

\abstract{
Bike-sharing, a key component of sustainable urban transport, is now embedded in everyday mobility, supporting short-distance trips and providing first- and last-mile connections to public transport. Systematically characterizing its spatiotemporal usage patterns is essential for revealing urban functions and activity rhythms and guiding bicycle deployment, return-space allocation and operational strategies across cities, yet overlapping travel demands across time and space obscure the underlying structures. Here we decompose time-varying origin–destination (OD) matrices of bike-sharing trips across five US cities (New York, Chicago, San Francisco, Boston and Washington, DC), identifying distinct temporal regimes—morning and evening peaks, work and leisure periods and special-event windows—and then spatially delineating corresponding functional zones, including employment and residential areas, leisure districts and special-event venues. Validation against real-world datasets—namely, office and residential land-use data, workplace job counts from LODES, and special-event locations and schedules—shows that the identified temporal regimes and functional zones agree well with observed urban activity patterns.
}

\maketitle
\section{Introduction}\label{sec:introduction}

Urban mobility systems face growing pressure to accommodate short-distance trips across increasingly complex and mixed-use city spaces \cite{Asensio2022,Moinse2026}. Shared bicycles have become an essential part of this urban infrastructure, with more than 10 million bicycles operating across over 2,000 systems worldwide to expand access to jobs, public services and leisure districts \cite{ZhangAccess2026,Lopes2025,RossPerez2022,Meddin2026}. The growing scale and diversity of these systems pose new challenges for urban transport planning, infrastructure provision and fleet management \cite{Steinacker2022,Moran2026,Shui2020}. Recent urban planning strategies reflect these demands: Washington, DC integrates bike-sharing into its transport development plans to foster community development, improve destination accessibility and enhance quality of life \cite{DDOT2020}, while Boston prioritizes service capacity and fleet reliability in employment hubs and high-density residential neighbourhoods \cite{BostonBikeShare}. Addressing these challenges requires a systematic understanding of the spatiotemporal usage patterns of bike-sharing, both to reveal the urban functions and activity rhythms underlying cycling flows and to guide bicycle deployment, return-space allocation and operational strategies across cities \cite{FaghihImani2017,DeBartolomeo2025,NeumannSaavedra2021}.

Large-scale bike-sharing datasets record the origins, destinations and timing of individual journeys at high spatial and temporal resolution, enabling researchers to trace how connections between urban locations vary over time \cite{Cai2026,XuBeijing2023}. Linking these records to land use and other built-environment characteristics allows the spatial determinants of cycling activity and their temporal variations to be examined \cite{Noland2019,Tang2024,LUFC2026}. Previous studies have revealed pronounced tidal flows between residential and employment areas, with cycling directions reversing between morning and evening peaks \cite{RossPerez2022,Meng2023,Li2026Cycling}. Further investigations of land-use complementarity have shown that evening peak flows connect employment areas not only to residential areas but also to entertainment destinations \cite{LUFC2026}. Cross-city studies have further revealed distinct spatial patterns of weekend cycling, ranging from concentrations around parks and waterfronts to more dispersed activity across urban centres \cite{AlcornJiao2023}. The association between commercial facilities and cycling demand also varies across cities and between working and non-working days \cite{Tang2024}. Beyond these recurring rhythms, special events can temporarily reorganize cycling flows, increasing departures near dispersed activity sites or concentrating trip origins and destinations around sporting venues \cite{Kuo2021,Jakar2026}.

Despite these advances, accurately characterizing the complex spatiotemporal dynamics of urban bike-sharing remains challenging. Compared with intercity mobility, bike-sharing operates at a much finer spatial scale, where residential, employment, commercial and recreational functions are unevenly distributed and closely interwoven, making it difficult to distinguish flows associated with different activities \cite{LiGravity2021,XuBeijing2023,LUFC2026}. Understanding urban cycling patterns therefore requires consideration of both when trips occur and which urban areas they connect \cite{Fraser2025}. Previous studies comparing morning and evening peaks have revealed aggregate flow characteristics during different periods, but such temporal classifications alone cannot identify which spatial connections exhibit recurring commuting rhythms \cite{RossPerez2022,Li2026Cycling}. Further complexity arises from substantial differences in functional composition, spatial layout and urban form across cities \cite{KnaapRey2024,Zhao2024}. For example, despite similar morning peaks, cycling flows may converge towards a central business district in cities with highly concentrated employment but form more dispersed networks in cities with multiple employment centres \cite{KnaapRey2024,Zhao2024,Li2026Cycling}. Taken together, these challenges highlight the need to identify distinct temporal regimes from overlapping bike-sharing flows and examine how their corresponding spatial connections reflect the functional organization of different cities.

Linking cycling rhythms to the functional organization of cities, however, requires a perspective that goes beyond the temporal activity profiles of individual locations. Previous studies have characterized cycling activity using temporal profiles of bicycle departures and arrivals, applying eigendecomposition and time-series clustering to identify characteristic usage patterns and their associations with the surrounding built environment \cite{Xu2019,LeeLeung2023}. These location-level profiles reveal when cycling activity intensifies or declines at particular locations, but similar departure and arrival profiles may arise from substantially different origin–destination connections \cite{Chang2024}. Examining the evolution of the entire cycling network therefore requires retaining both the direction of individual flows and their temporal variations \cite{Fraser2025,Zhao2024}. Matrix and tensor decomposition offer a means of extracting latent spatiotemporal structures from such mobility data \cite{Zhu2026}. Rooted in statistical physics, eigen-microstate analysis (EMA) provides a theoretical framework for characterizing the collective behaviour and dynamic evolution of complex systems \cite{Hu2019,Sun2021,LiuRG2022,Zhang2024SOCEMA}. By decomposing ensembles of observed system configurations, EMA captures coordinated variations among system components and identifies dominant collective modes and their temporal evolution \cite{Sun2021,Zhang2024SOCEMA,Brain2023}. This approach has been used to reveal large-scale patterns of climate variability and nonlocal correlations in passenger stranding across subway networks \cite{Tu2025,Salinity2026,Ozone2024,Xie2026,Li2025SubwayEMA}. Here we adapt this framework to directed transport networks represented by time-varying origin–destination (OD) matrices, treating the configuration of OD flows at each time interval as a microstate and each ordered OD pair as a distinct component. This formulation preserves the directional asymmetry of cycling flows and enables the extraction of characteristic spatial modes, their temporal evolution and statistical weights. By examining the correspondence between these modes and observed urban activities, we evaluate the applicability of EMA to directed transport networks and its capacity to reveal the dynamic functional organization of cities.

In this work, we apply the adapted EMA framework to investigate the spatiotemporal usage patterns of bike-sharing and their relationships with urban functions across five US cities (New York, Chicago, San Francisco, Boston and Washington, DC). Specifically, we decompose time-varying origin–destination (OD) matrices to identify distinct temporal regimes underlying cycling flows. Using the corresponding spatial modes, we delineate urban functional zones and examine the similarities and differences in their spatial connections across cities. Finally, we validate the identified temporal regimes and functional zones against empirical data on working hours, urban functional zoning and event locations and schedules, thereby linking the extracted modes to observed urban activities.

\section{Data}\label{sec:data}
\subsection{Bike-sharing trip data}
We used the August 2025 trip files published by Citi Bike in New York, Divvy in Chicago, Bay Wheels in San Francisco, Bluebikes in the Boston area, and Capital Bikeshare in Washington, DC. Each record contains the start and end times, the geographical coordinates of the origin and destination, the membership type, and the bicycle type. We excluded invalid and duplicate records, as well as trips lasting less than 60 seconds.

For the Boston area, we used 191 one-kilometre grid cells covering the core Bluebikes station cluster, which extends into neighbouring municipalities. For the other four cities, we used their municipal boundaries. Each study area was divided into 1 km \(\times\) 1 km grid cells. The origins and destinations of individual trips were assigned to the corresponding grid cells according to their geographical coordinates. We retained only trips with both endpoints within the study area and located in different grid cells, and aggregated these trips into hourly directed flows between grid cells. A total of 6,487,811 trips were retained for analysis across the five cities. Table~\ref{tab:bikeshare-data} summarizes the retained trips. OD distance is the straight-line distance between the recorded trip endpoints.

During the study period, several special events took place in New York, Chicago, and San Francisco. On August 2, 9, and 16, New York held an open-streets event in Manhattan, known as Summer Streets, to encourage walking, cycling, and outdoor activities. Chicago hosted the Lollapalooza music festival in Grant Park from 31 July to 3 August 2025. On August 16--17, Chicago hosted a major aviation and water show along the shore of Lake Michigan, known as the Chicago Air \& Water Show. San Francisco hosted three music events in Golden Gate Park: Dead \& Company on August 1--3, Outside Lands on August 8--10, and Zach Bryan on August 15. Event locations and dates came from public notices issued by the New York City Department of Transportation, the Chicago Department of Cultural Affairs and Special Events, and the San Francisco Municipal Transportation Agency, and from the official Lollapalooza ticket listing. Table~\ref{tab:bikeshare-data} lists the events by city.

\begingroup
\let\table\tableorg
\let\endtable\endtableorg
\begin{table}[H]
	\centering
	\captionsetup{labelsep=period,justification=justified,singlelinecheck=false}
	\caption{\textbf{Descriptive statistics of bike-sharing trips and special events during the study period.} The table shows the trips after data cleaning, mean trip distance and mean trip duration for each city, as well as the names and dates of major special events.}
	\label{tab:bikeshare-data}
	\small
	\setlength{\tabcolsep}{4pt}
	\renewcommand{\arraystretch}{1.35}
	\begin{tabularx}{\linewidth}{@{}l c c c >{\raggedright\arraybackslash}X@{}}
		\toprule
		City & Total trips & \shortstack{Mean trip distance\\(km)} & \shortstack{Mean trip duration\\(min)} & Special events \\
		\midrule
		New York & 4,525,042 & 2.36 & 14.43 & Summer Streets (2, 9 and 16 August) \\
		Chicago & 673,758 & 2.65 & 16.40 & Lollapalooza (31 July--3 August)\newline Chicago Air \& Water Show (16--17 August) \\
		San Francisco & 345,407 & 2.34 & 13.97 & Dead \& Company (1--3 August)\newline Outside Lands (8--10 August)\newline Zach Bryan (15 August) \\
		Boston & 486,153 & 2.23 & 16.68 & --- \\
		Washington, DC & 457,451 & 2.12 & 14.01 & --- \\
		\bottomrule
	\end{tabularx}
\end{table}
\endgroup

\subsection{Urban built environment data}

Workplace employment counts came from the US Census Bureau's 2023 Workplace Area Characteristics (WAC) files in the LEHD Origin--Destination Employment Statistics (LODES). We assigned jobs to the \(1\,\mathrm{km}\times1\,\mathrm{km}\) grid cells using the internal points of the 2020 census blocks.

New York land-use data came from the Department of City Planning's PLUTO release 26v2. For Washington, DC, we used the Existing Land Use dataset from Open Data DC. We used the City of Boston's FY2026 property assessment parcels within Boston and MassGIS property tax parcels in the adjacent municipalities (FY2024--2027). Chicago land use came from the Chicago Metropolitan Agency for Planning's 2023 Land Use Inventory. San Francisco land use came from the Planning Department's March 2023 Land Use Database, which retains the 2020 commercial floor-area data. We calculated office and residential shares within each grid cell using recorded floor area in New York and San Francisco and valid mapped land area in the other three cities.

The boundaries of parks and public open spaces came from NYC Parks Properties, DC GIS National Parks, Boston's EGIS Park, Chicago Park District Boundaries, and San Francisco Recreation and Parks' RPD Parks. Section~1 of the Supplementary Information provides the dataset access details.

\section{Methods}
\label{sec:methods}
\subsection{Eigen-microstate analysis}
\label{sec:methods-ema}

\begin{figure}[!htb]
	\centering
	\includegraphics[width=\linewidth]{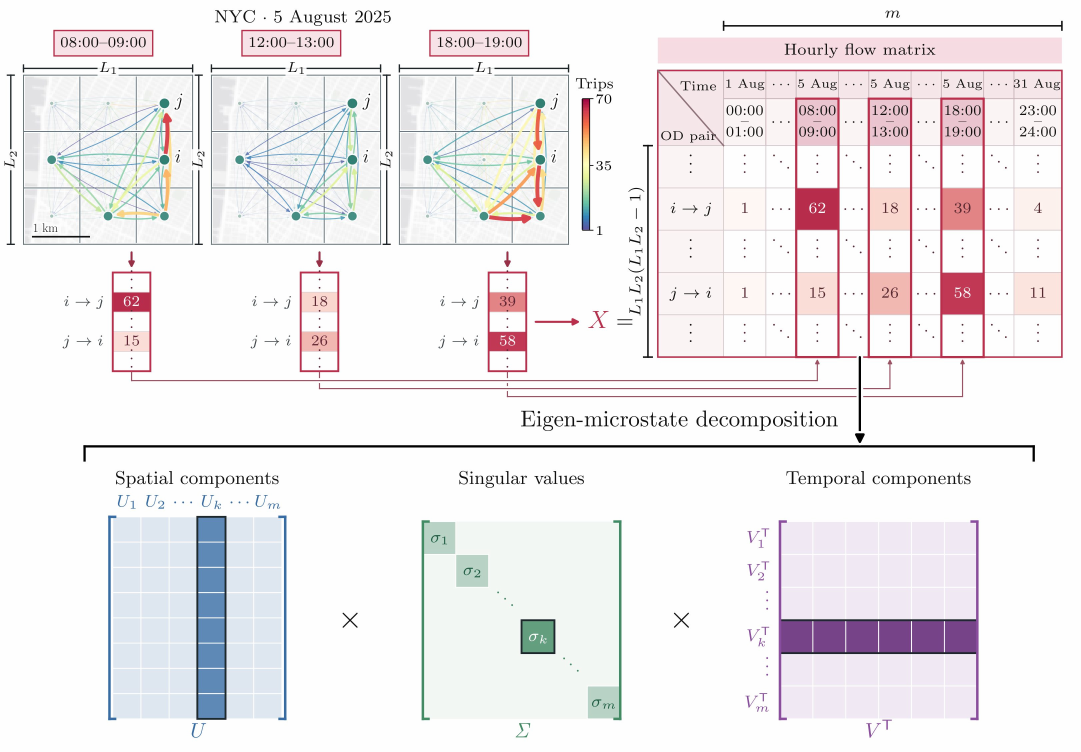}
	\captionsetup{labelsep=bar,justification=justified,singlelinecheck=false}
	\caption{\textbf{Construction and eigen-microstate decomposition of the hourly bike-sharing OD matrix in New York.}
		Three hourly bike-sharing networks in New York on 5 August 2025 show how directed trip counts are arranged into an hourly OD matrix $X$ (rows as directed OD pairs, columns as hourly network microstates). Singular value decomposition ($X = U\Sigma V^{\mathsf T}$) yields spatial components $U$, singular values $\Sigma$ and temporal components $V^{\mathsf T}$.}
	\label{fig:m1_schematic}
\end{figure}

Figure~\ref{fig:m1_schematic} illustrates the construction and decomposition of the time-varying origin--destination (OD) matrix for a directed bike-sharing network. Spatially, we divided the study area of each city into
\(1\,\mathrm{km}\times1\,\mathrm{km}\) grid cells.
Assuming that the grid is \(L_1\) cells wide and \(L_2\) cells high, there are \(L_1L_2(L_1L_2-1)\) possible directed origin--destination (OD) pairs between distinct cells.
Temporally, we divided the study period into \(m\)
consecutive time intervals, each lasting one hour,
denoted by \([t_0,t_1), [t_1,t_2), \ldots,
[t_{k-1},t_k), \ldots, [t_{m-1},t_m)\).

The network microstate in the \(k\)th time interval records the number of rides for each directed OD pair. For cells \(i\) and \(j\) in Fig.~\ref{fig:m1_schematic}, \(x_{ij}(t_{k-1},t_k)\) is the number of rides from \(i\) to \(j\) that began during the interval \([t_{k-1},t_k)\), and \(x_{ji}(t_{k-1},t_k)\) is the corresponding number in the reverse direction. The two directions occupy separate entries in the microstate column vector \(\boldsymbol{x}(t_{k-1},t_k)=\bigl(\ldots,\,x_{ij}(t_{k-1},t_k),\,\ldots,\,x_{ji}(t_{k-1},t_k),\,\ldots\bigr)^{\mathsf T}\). Arranging these vectors as columns in chronological order gives the hourly OD matrix for each city,
\begin{equation}
	X=\bigl[
	\boldsymbol{x}(t_0,t_1),\,
	\boldsymbol{x}(t_1,t_2),\,
	\ldots,\,
	\boldsymbol{x}(t_{k-1},t_k),\,
	\ldots,\,
	\boldsymbol{x}(t_{m-1},t_m)
	\bigr].
\end{equation}

The matrix \(X\) has \(L_1L_2(L_1L_2-1)\) rows and \(m\) columns, with \(L_1L_2(L_1L_2-1)\geq m\). It represents the statistical ensemble of hourly network microstates of the city's bike-sharing system. Following the eigen-microstate framework \cite{Hu2019,Sun2021,Brain2023}, we perform the reduced singular value decomposition of \(X\),
\begin{equation}
	X=U\Sigma V^{\mathsf T}.
\end{equation}

For mode \(k\), the \(k\)th column \(U_k\) of \(U\) gives the spatial component across directed OD pairs, the \(k\)th diagonal entry \(\sigma_k\) of \(\Sigma\) is the corresponding singular value, and the \(k\)th row \(V_k^{\mathsf T}\) of \(V^{\mathsf T}\) gives the temporal component across time intervals. The contribution of mode \(k\) to \(X\) is \(\sigma_k U_kV_k^{\mathsf T}\). We order the \(m\) singular values as \(\sigma_1\geq\sigma_2\geq\cdots\geq\sigma_m\geq0\).

The weight of mode \(k\) is defined as
\begin{equation}
	p_k=\frac{\sigma_k^2}{\displaystyle\sum_{\ell=1}^{m}\sigma_\ell^2},
	\qquad k=1,\ldots,m.
\end{equation}
The weights quantify the relative contributions of different modes, with \(\sum_{k=1}^{m}p_k=1\). We examine the temporal components to identify characteristic patterns of bike-sharing activity and the corresponding spatial components to reveal the spatial organization of these patterns.

\section{Results}\label{sec:results}
\subsection{Trip volumes}

\begin{figure}[!htb]
	\centering
	\includegraphics[width=0.58\linewidth]{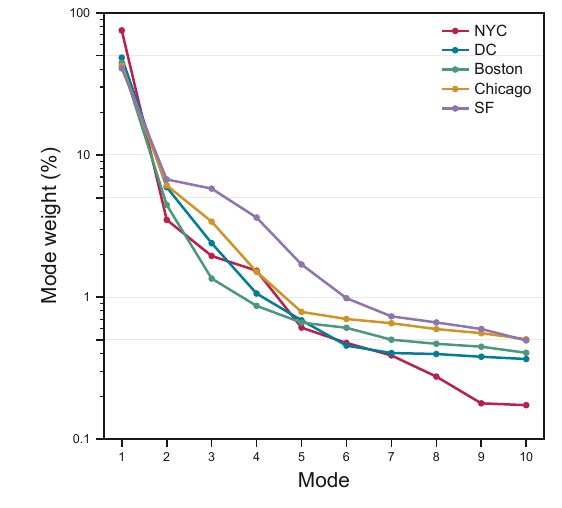}
	\captionsetup{labelsep=bar,justification=justified,singlelinecheck=false}
	\caption{\textbf{Mode weights of the first ten eigen-microstates across five cities.}
		See Supplementary Fig.~1 for the full mode-weight spectra.
		In the legend, NYC denotes New York, DC denotes Washington, DC, and SF denotes San Francisco.}
	\label{fig:m1_spectrum}
\end{figure}

Although bike-sharing trips in each city involve thousands to tens of thousands of directed OD connections, their main spatiotemporal patterns can be described by a small number of modes (Fig.~\ref{fig:m1_spectrum}). The weight of the first mode ranges from 40.6\% to 75.1\%, with the highest value observed in New York. The weight drops sharply to 3.5\%--6.7\% for the second mode and decreases further for subsequent modes. The first five modes collectively account for more than 50\% of the total weight in all five cities. Based on the temporal characteristics of these modes, we identify four types of bike-sharing patterns associated with daily rhythms in trip volumes, morning and evening peaks, differences between weekdays and weekends, and special events.

\begin{figure}[!htb]
	\centering
	\includegraphics[width=\linewidth]{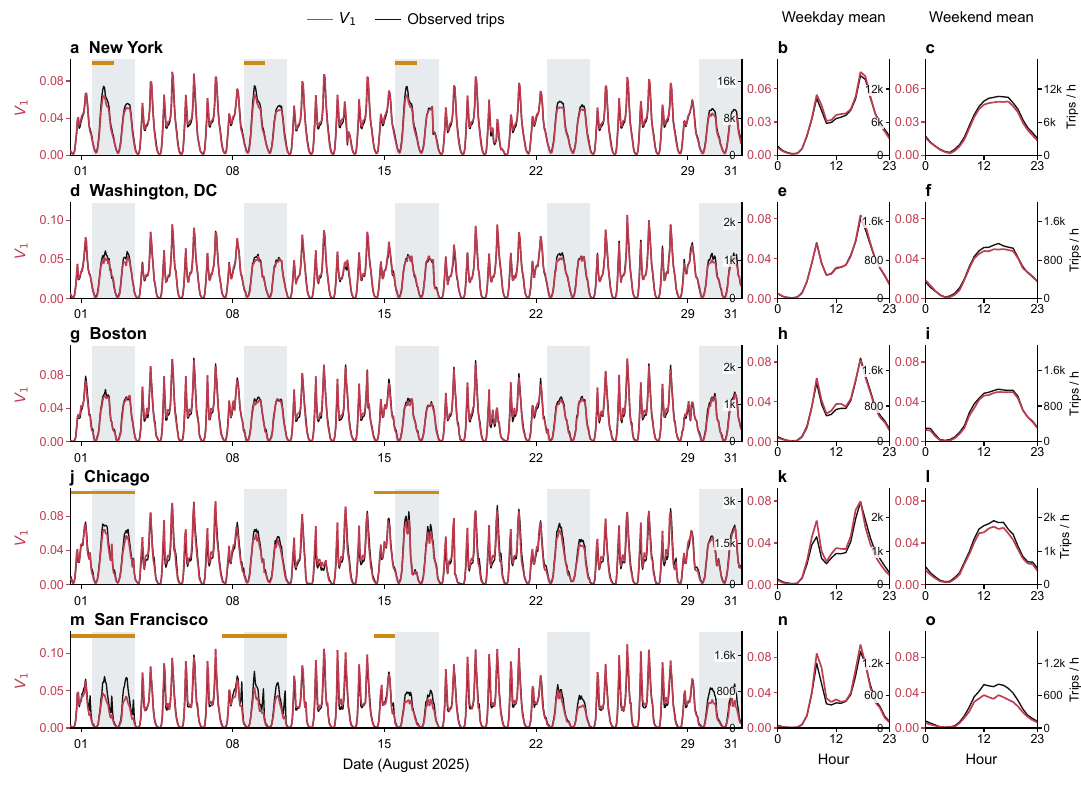}
	\captionsetup{labelsep=bar,justification=justified,singlelinecheck=false}
	\caption{\textbf{Temporal components of the first mode and observed trips across five cities.} Each row represents a city. The left column shows hourly variations in August 2025, while the middle and right columns show the mean values at each hour of the day on weekdays and weekends, respectively. Red curves represent the temporal component \(V_1\), and black curves represent observed trip counts. Grey shading indicates weekends. Yellow bars indicate special-event periods excluded from the calculation of weekday and weekend means.}
	\label{fig:m1_temporal}
\end{figure}

Figure~\ref{fig:m1_temporal} shows the temporal patterns of the first mode, represented by its temporal component \(V_1\) (red curves), across the five cities. In all five cities, \(V_1\) remains positive and exhibits a pronounced daily cycle. Comparison with observed trip volumes (black curves) reveals a close agreement in their temporal patterns, with Pearson correlation coefficients between the corresponding mean daily profiles averaging 0.985 across the five cities. On weekdays, both exhibit morning and evening peaks at 08:00--09:00 and 17:00--18:00, whereas on weekends, both exhibit a broad peak from midday to the afternoon. These results indicate that the first mode captures the daily variations in overall bike-sharing activity, and its corresponding spatial component \(U_1\) allows us to identify the principal OD connections underlying this daily rhythm.

\begin{figure}[!htb]
	\centering
	\includegraphics[width=\linewidth]{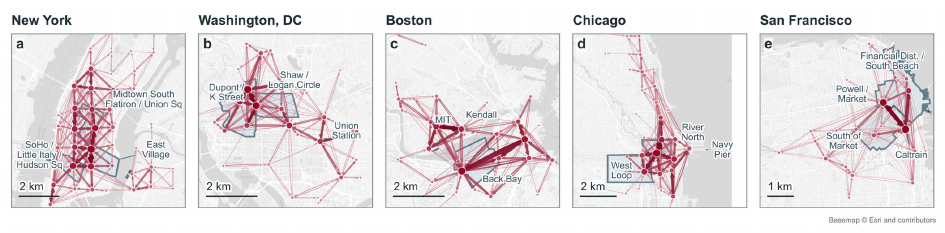}
	\captionsetup{labelsep=bar,justification=justified,singlelinecheck=false}
	\caption{\textbf{Spatial components of the first mode across five cities.} \textbf{a--e,} New York (\textbf{a}), Washington, DC (\textbf{b}), Boston (\textbf{c}), Chicago (\textbf{d}) and San Francisco (\textbf{e}). Arrows show the spatial components of \(U_1\), with arrow width and colour intensity increasing with \(U_1\). Outlined and labelled areas highlight key districts and nodes associated with these components.}
	\label{fig:m1_spatial}
\end{figure}

Figure~\ref{fig:m1_spatial} shows the distribution of the spatial component $U_1$ of the first mode across the five cities. We find that a remarkably small fraction (0.88--2.98\%) of active OD connections accounts for 80\% of this spatial component and carries 32.4--39.9\% of the monthly trips. More notably, almost all of these connections (96.9--100\%) recorded trips on every day of the study period (Supplementary Table~1). Spatially, these connections are predominantly concentrated in central urban areas. In New York, the principal connections extend along Manhattan from north to south, with particularly high concentrations in Midtown South, Flatiron--Union Square and SoHo, where office and commercial activities are concentrated. In Washington, DC, these connections are concentrated around Dupont Circle, K Street, Shaw, Logan Circle and Union Station. Boston exhibits a distinct cross-river travel pattern, with several connections spanning the Charles River, linking the MIT campus and the Kendall Square technology and research district in Cambridge with Back Bay in Boston. In Chicago, these connections are mainly distributed around the traditional central business district, the Loop, particularly in West Loop and River North. In San Francisco, the principal connections are concentrated around the Financial District, South Beach and South of Market, including areas near Powell Street and Caltrain.

\subsection{Morning and evening peaks}

\begin{figure}[!htb]
	\centering
	\includegraphics[width=\linewidth]{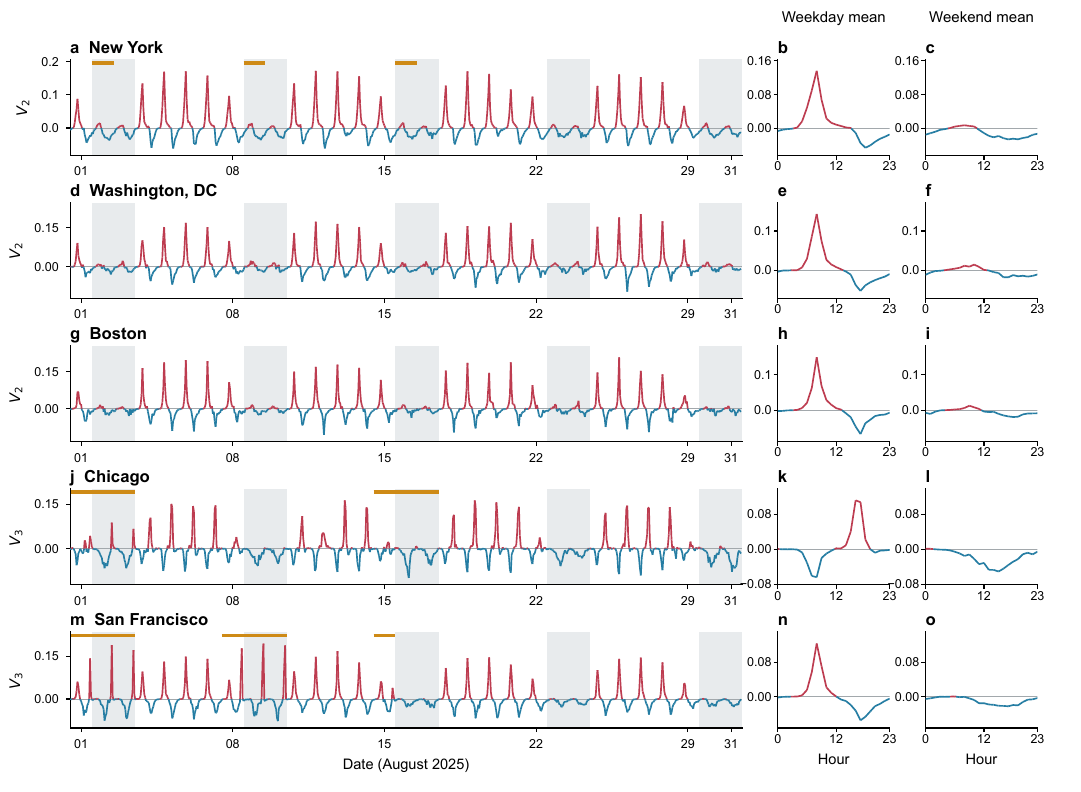}
	\captionsetup{labelsep=bar,justification=justified,singlelinecheck=false}
	\caption{\textbf{Temporal components associated with morning and evening peaks across five cities.} Each row represents a city. The left column shows hourly variations in August 2025, while the middle and right columns show the mean values at each hour of the day on weekdays and weekends, respectively. Red and blue indicate positive and negative values of the temporal components, respectively. Grey shading indicates weekends. Yellow bars indicate special-event periods excluded from the calculation of weekday and weekend means.}
	\label{fig:fig02}
\end{figure}

Figure~\ref{fig:fig02} shows the temporal components associated with morning and evening peaks across the five cities, corresponding to the second mode \(V_2\) in New York, Washington, DC, and Boston, and the third mode \(V_3\) in Chicago and San Francisco. In all five cities, the mean values of the temporal components during weekday morning (07:00--10:00) and evening (17:00--20:00) periods have opposite signs. Chicago exhibits negative values in the morning and positive values in the evening, whereas the other four cities exhibit the reverse pattern. This alternation recurs on weekdays but becomes much weaker on weekends, indicating that the pattern primarily captures weekday morning and evening commuting by bike-sharing~\cite{RossPerez2022}. In Chicago and San Francisco, \(V_3\) exhibits unusual positive peaks on some special-event dates, as discussed in Section~\ref{sec:special-events}.

\begin{figure}[!htb]
	\centering
	\includegraphics[width=0.86\linewidth]{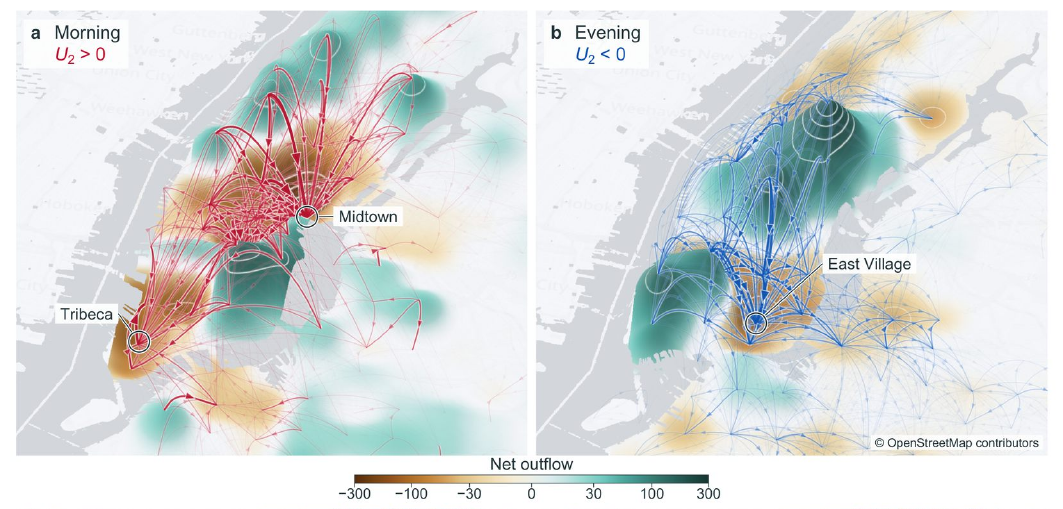}
	\captionsetup{labelsep=bar,justification=justified,singlelinecheck=false}
	\caption{\textbf{Spatial components and net outflow associated with morning and evening bike-sharing in New York.} The left and right panels show the spatial components overlaid on mean hourly net outflow during weekday morning (07:00–10:00) and evening (17:00–20:00) periods, respectively. Red and blue arrows show positive and negative components of \(U_2\), respectively. Ochre and teal show net inflow and net outflow, respectively.}
	\label{fig:fig03}
\end{figure}

Figure~\ref{fig:fig03} shows the spatial component \(U_2\) and net outflow associated with morning and evening peaks in New York. Red and blue arrows represent directed OD connections with positive and negative \(U_2\) values, respectively. The spatial components of the other four cities are shown in Supplementary Figs.~2--5. To examine the travel characteristics of the areas connected by these OD connections, we calculated the mean hourly net outflow for each grid cell during weekday morning (07:00--10:00) and evening (17:00--20:00) periods. Net outflow is defined as the number of trips from a grid cell minus the number of trips to it. Ochre and teal represent net inflow and net outflow, respectively (Fig.~\ref{fig:fig03}a,b).

\begin{figure}[!htb]
	\centering
	\includegraphics[width=0.86\linewidth]{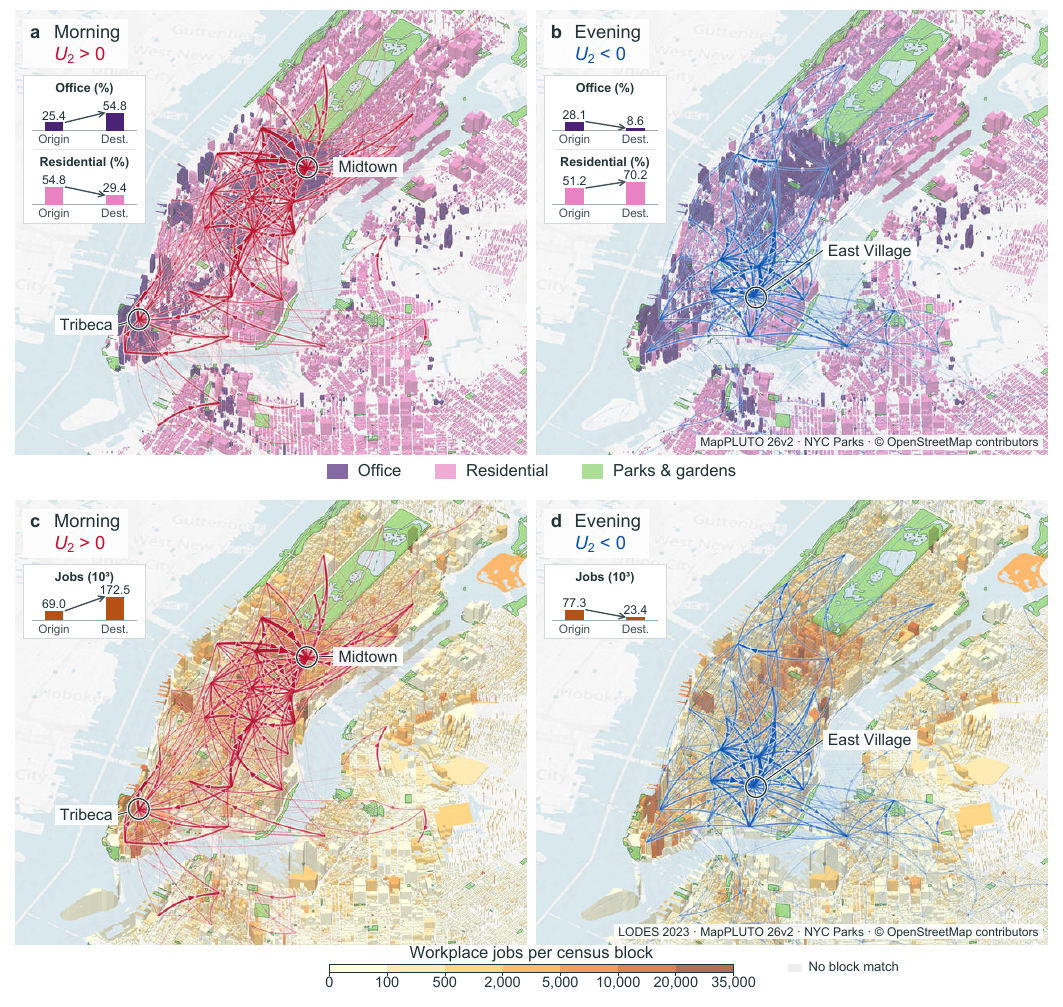}
	\captionsetup{labelsep=bar,justification=justified,singlelinecheck=false}
	\caption{\textbf{Spatial components, land use and workplace jobs associated with morning and evening bike-sharing in New York.} The top row shows the spatial components overlaid on office, residential and park areas. The bottom row shows the same spatial components overlaid on the spatial distribution of workplace jobs from LODES. The left and right columns show morning- and evening-associated connections, respectively. Red and blue arrows show positive and negative components of \(U_2\), respectively.}
	\label{fig:m2_nyc_land_jobs}
\end{figure}

Notably, Midtown and East Village exchange their roles between the morning and evening peaks: Midtown changes from the grid cell with the largest net inflow in the morning to that with the largest net outflow in the evening, whereas East Village exhibits the opposite pattern. This reversal occurs in the three labelled grid cells in Midtown, Tribeca, and East Village on all weekdays. By further examining the distributions of land use (Fig.~\ref{fig:m2_nyc_land_jobs}a,b) and workplace jobs from LODES (Fig.~\ref{fig:m2_nyc_land_jobs}c,d), we find that morning-associated connections converge on office-dominated areas with high concentrations of workplace jobs, such as Midtown and Tribeca, whereas evening-associated connections are directed more towards residential areas around East Village.

Similar spatial patterns appear in the other four cities (Supplementary Figs.~2--5). Despite differences in the spatial distribution of workplaces and residences across cities, morning and evening bike-sharing exhibit consistent directional patterns: morning-associated connections lead predominantly from residential areas towards office areas, whereas evening-associated connections exhibit the reverse pattern. We further examined the spatial distribution of workplace jobs from LODES and found that, across the five cities, morning destinations have 2.0--6.8 times as many workplace jobs as origins, whereas evening origins have 2.9--7.3 times as many as destinations (Supplementary Table~2).

\begin{figure}[!htb]
	\centering
	\includegraphics[width=0.93\linewidth]{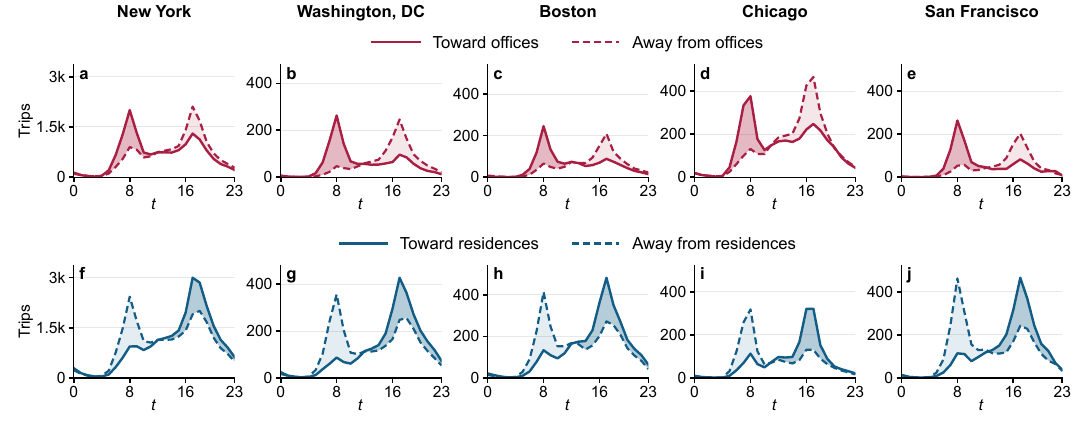}
	\captionsetup{labelsep=bar,justification=justified,singlelinecheck=false}
	\caption{\textbf{Observed trips from and to office and residential areas on weekdays across five cities.} The top and bottom rows show the mean trips at each hour of the day for office and residential areas, respectively. Solid and dashed curves show trips to and from these areas between the same pairs of locations, respectively.}
	\label{fig:m2_bidirectional}
\end{figure}

In all five cities, trips to office areas peak in the morning, whereas trips from office areas peak in the evening. Residential areas exhibit the opposite pattern, with trips from residential areas peaking in the morning and trips to residential areas peaking in the evening (Fig.~\ref{fig:m2_bidirectional}). On the selected connections, we compared trips starting at 07:00--10:00 and 17:00--20:00 on weekdays (Supplementary Table~3). Evening trips were longer in both duration and distance in New York, Boston and Chicago, and shorter in both in San Francisco. In Washington, DC, evening trips lasted longer and had shorter distances.

\FloatBarrier
\subsection{Work and leisure}

\begin{figure}[!htb]
	\centering
	\includegraphics[width=0.9\linewidth]{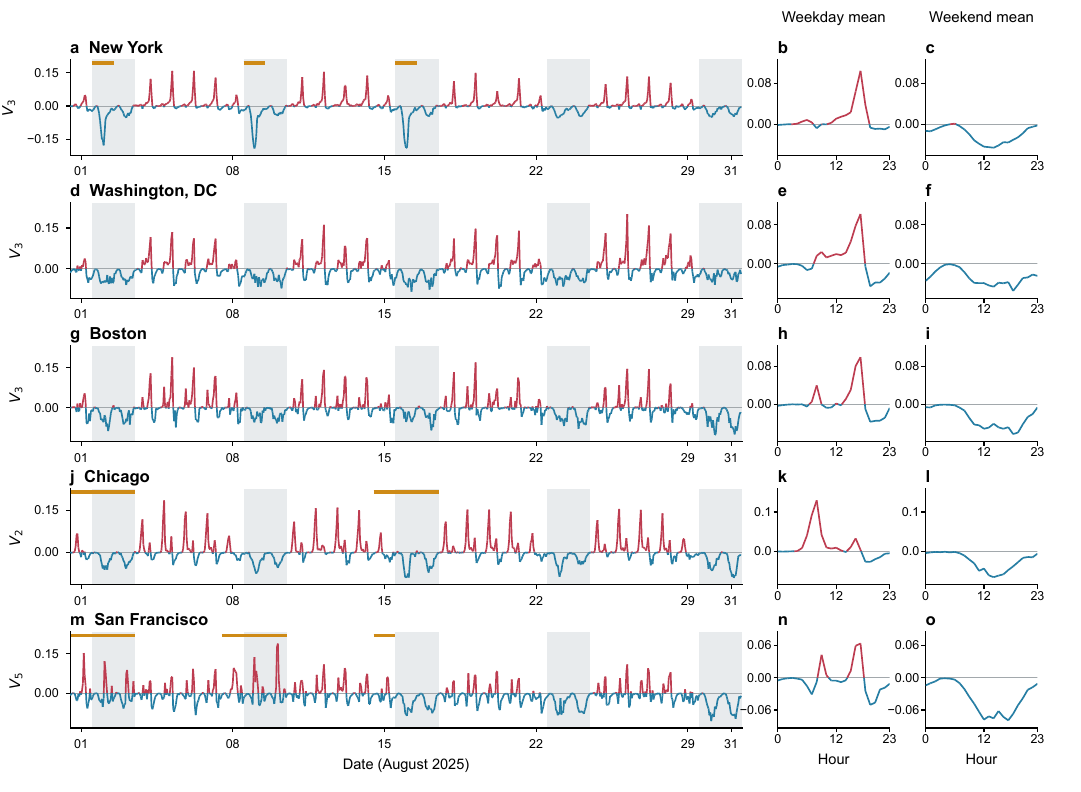}
	\captionsetup{labelsep=bar,justification=justified,singlelinecheck=false}
	\caption{\textbf{Temporal components associated with weekday and weekend bike-sharing across five cities.} Each row represents a city. The left column shows hourly variations in August 2025, while the middle and right columns show the mean values at each hour of the day on weekdays and weekends, respectively. Red and blue indicate positive and negative values of the temporal components, respectively. Grey shading indicates weekends. Yellow bars indicate special-event periods excluded from the calculation of weekday and weekend means.}
	\label{fig:fig05}
\end{figure}

Figure~\ref{fig:fig05} shows the temporal patterns associated with weekday and weekend bike-sharing across the five cities. These patterns are captured by the temporal component \(V_3\) in New York, Washington, DC, and Boston, and by \(V_2\) and \(V_5\) in Chicago and San Francisco, respectively. In all five cities, the temporal components exhibit short positive peaks during commuting hours on weekdays, whereas negative values persist throughout much of the daytime on weekends. On some special-event weekends, $V_3$ in New York shows unusually deep negative troughs, whereas daytime $V_5$ in San Francisco turns positive (Fig.~\ref{fig:fig05}a,m, with event details in Section~\ref{sec:special-events}).

\begin{figure}[H]
	\centering
	\includegraphics[width=0.94\linewidth]{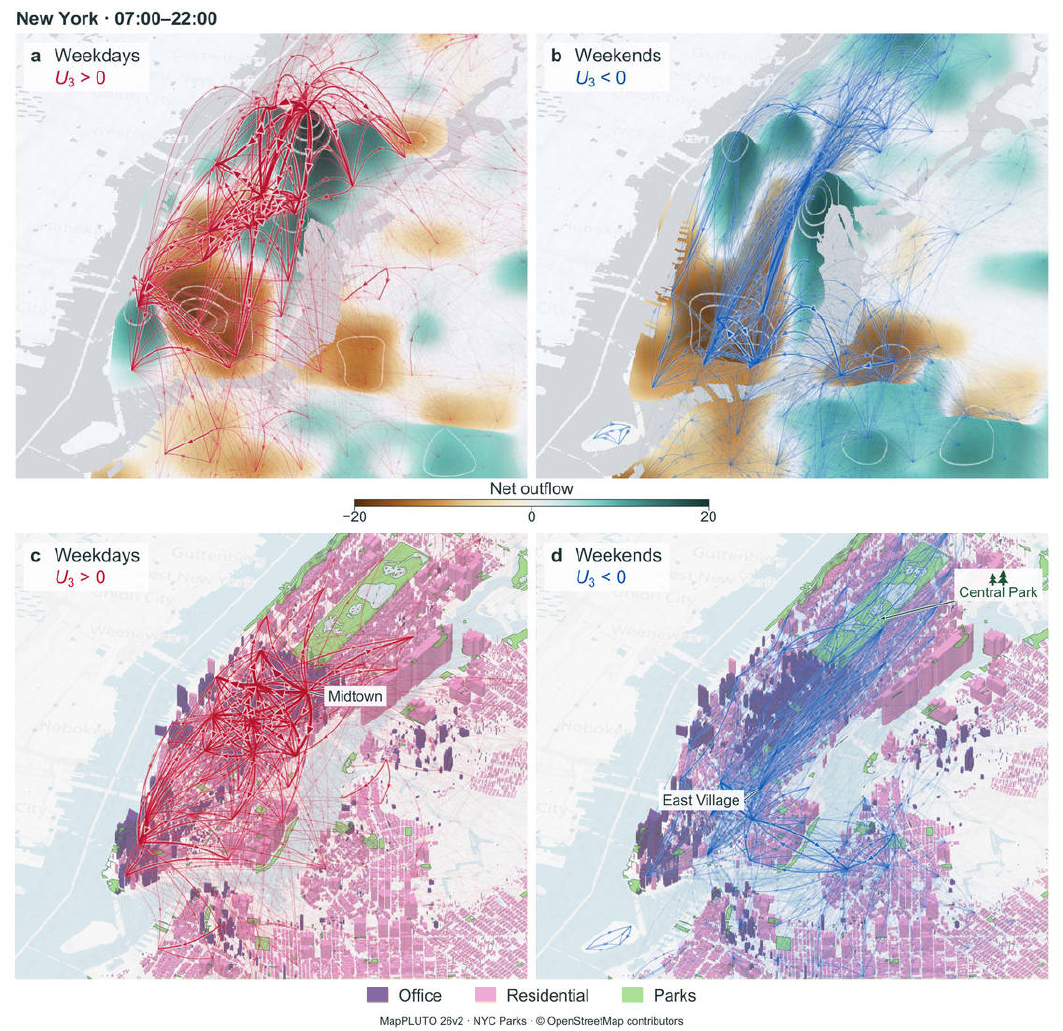}
	\captionsetup{labelsep=bar,justification=justified,singlelinecheck=false}
	\caption{\textbf{Spatial components and net outflow associated with weekday and weekend bike-sharing in New York.} The top row shows the spatial components overlaid on mean hourly net outflow on weekdays and weekends, based on all trips starting between 07:00 and 22:00 local time in August 2025. The bottom row shows the same spatial components overlaid on office, residential and park areas. Red and blue arrows show positive and negative components of \(U_3\), respectively.}
	\label{fig:m3_nyc}
\end{figure}

In New York, weekend-associated OD connections extend northwards along Manhattan from the East Village, connecting Central Park and its surrounding areas, whereas weekday-associated connections are concentrated in office districts such as Midtown (Fig.~\ref{fig:m3_nyc}c,d). This shift reflects the transition from work-related travel to leisure activities on weekends.

Around Midtown, mean net outflow drops from 19.4 trips per hour on weekdays to 1.6 on weekends, showing that directional imbalance around this office area largely disappears on weekends (Fig.~\ref{fig:m3_nyc}a,b).

\begin{figure}[H]
	\centering
	\includegraphics[width=0.94\linewidth]{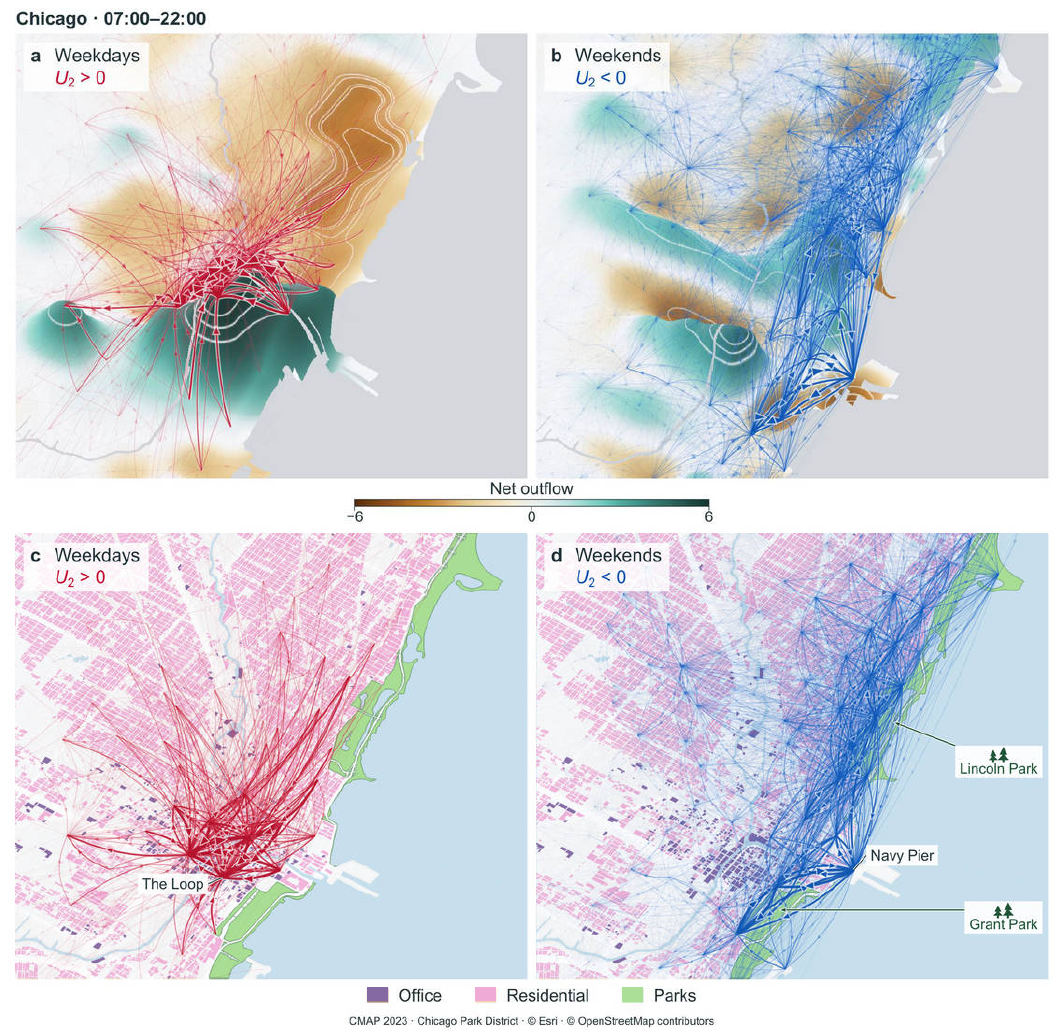}
	\captionsetup{labelsep=bar,justification=justified,singlelinecheck=false}
	\caption{\textbf{Spatial components and net outflow associated with weekday and weekend bike-sharing in Chicago.} The top row shows the spatial components overlaid on mean hourly net outflow on weekdays and weekends, based on all trips starting between 07:00 and 22:00 local time in August 2025. The bottom row shows the same spatial components overlaid on office, residential and park areas. Red and blue arrows show positive and negative components of \(U_2\), respectively.}
	\label{fig:m3_chicago}
\end{figure}

In Chicago, weekend-associated OD connections extend along the Lake Michigan waterfront, linking leisure destinations such as Lincoln Park, Navy Pier and Grant Park, whereas weekday-associated connections are concentrated in the Loop business district (Fig.~\ref{fig:m3_chicago}c,d). This pattern highlights the role of the waterfront as a major destination for weekend leisure activities.

Around Navy Pier, trips nearly double on weekends in both directions: trips from the area rise from 24.3 to 47.9 per hour, and trips to the area rise from 23.9 to 50.3 per hour, while net outflow stays near zero (Fig.~\ref{fig:m3_chicago}a,b).

Across all five cities, weekend bike-sharing is more closely associated with leisure areas and public open spaces, whereas weekday bike-sharing is more concentrated around office districts. Although the spatial distribution of leisure destinations varies across cities, this transition from work-related to leisure-related mobility is consistently observed (see Supplementary Fig.~6 for the other three cities and Supplementary Tables~4 and~5 for the five-city comparison). Furthermore, weekend trips along the same OD connections last 1.6--3.6~min longer than weekday trips across all five cities, while mean straight-line trip distances remain nearly unchanged (trip-level means in Supplementary Table~6 and same-OD comparisons in Supplementary Table~7).

\FloatBarrier
\subsection{Special events}\label{sec:special-events}

\begin{figure}[!htb]
	\centering
	\includegraphics[width=0.81\linewidth]{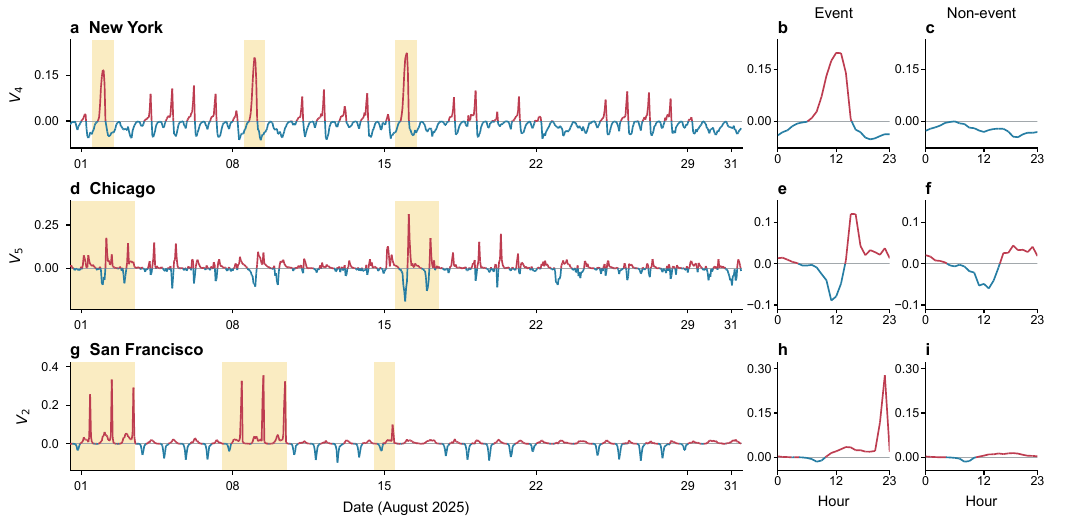}
	\captionsetup{labelsep=bar,justification=justified,singlelinecheck=false}
	\caption{\textbf{Temporal components associated with special events in New York, Chicago and San Francisco.} Each row represents a city. The left column shows hourly variations in August 2025, while the middle and right columns show the mean values at each hour of the day on event and non-event days, respectively. Red and blue indicate positive and negative values of the temporal components, respectively. Yellow shading indicates special-event dates.}
	\label{fig:fig07}
\end{figure}

Figure~\ref{fig:fig07} shows the temporal components associated with special events in New York, Chicago and San Francisco. We find that \(V_4\) in New York remains strongly positive for several hours around midday during Summer Streets, whereas \(V_5\) in Chicago exhibits a negative trough in the morning and a positive peak in the afternoon during the Air \& Water Show. Chicago also exhibits brief nighttime peaks in \(V_3\) during Lollapalooza earlier in the month (Fig.~\ref{fig:fig02}j). In San Francisco, \(V_2\) exhibits sharp nighttime peaks on dates with music events in Golden Gate Park, while \(V_3\) also exhibits unusual positive peaks on some special-event dates (Fig.~\ref{fig:fig02}m).

\begin{figure}[H]
	\centering
	\includegraphics[width=0.87\linewidth]{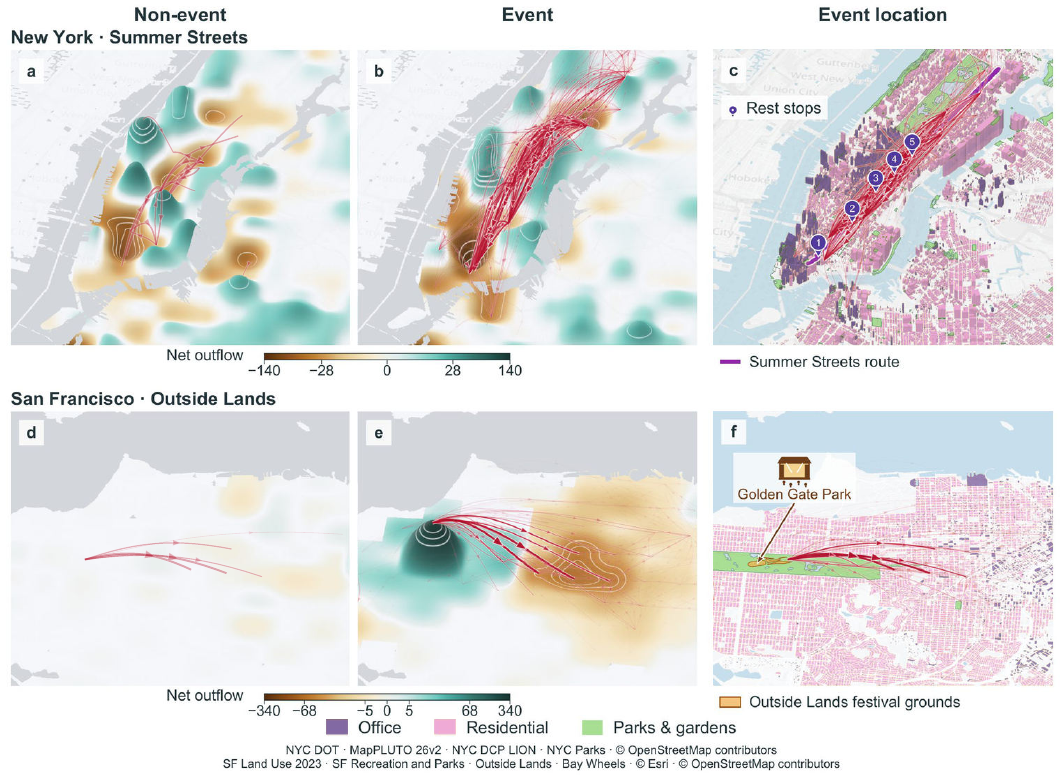}
	\captionsetup{labelsep=bar,justification=justified,singlelinecheck=false}
	\caption{\textbf{Spatial components and net outflow associated with special events in New York and San Francisco.} The top row shows Summer Streets in New York (12:00--13:00, with the purple line and numbered markers indicating the route and rest stops), and the bottom row shows Outside Lands in San Francisco (22:00--23:00, with the orange outline indicating the festival grounds). The left column shows mean hourly net outflow on non-event days, the middle column overlays spatial components on mean hourly net outflow on event days, and the right column overlays them on land use and event locations. Red arrows show positive components of \(U_4\) in New York (\textbf{b, c}) and \(U_2\) in San Francisco; ochre and teal show net inflow and net outflow, respectively.}
	\label{fig:event_space}
\end{figure}

\begin{figure}[H]
	\centering
	\includegraphics[width=0.92\linewidth]{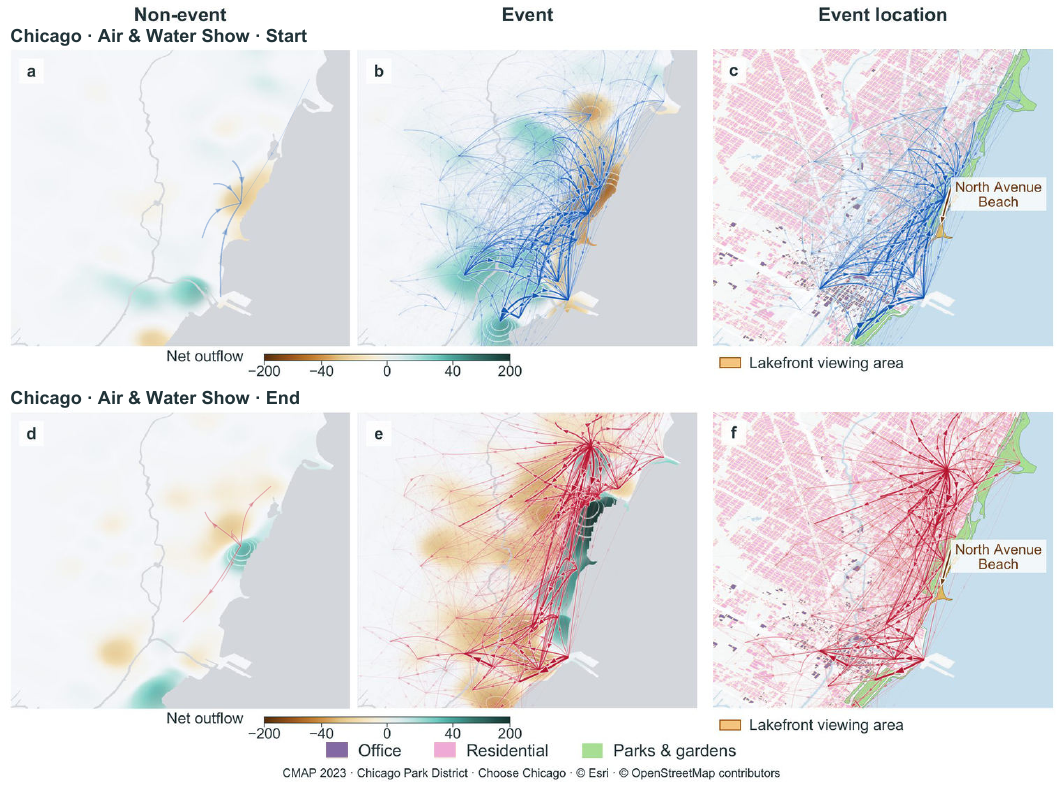}
	\captionsetup{labelsep=bar,justification=justified,singlelinecheck=false}
	\caption{\textbf{Spatial components and net outflow associated with the Chicago Air \& Water Show.} The top row shows morning trips to the event location (11:00--12:00), and the bottom row shows afternoon trips from the event location (15:00--16:00). The left column shows mean hourly net outflow on non-event days, the middle column overlays spatial components on mean hourly net outflow on event days, and the right column overlays them on land use and the event location. Blue and red arrows show negative and positive components of \(U_5\), respectively; ochre and teal show net inflow and net outflow, respectively. The orange outline indicates the lakefront viewing area around North Avenue Beach.}
	\label{fig:chicago_event}
\end{figure}

\begin{figure}[!htb]
	\centering
	\includegraphics[width=\linewidth]{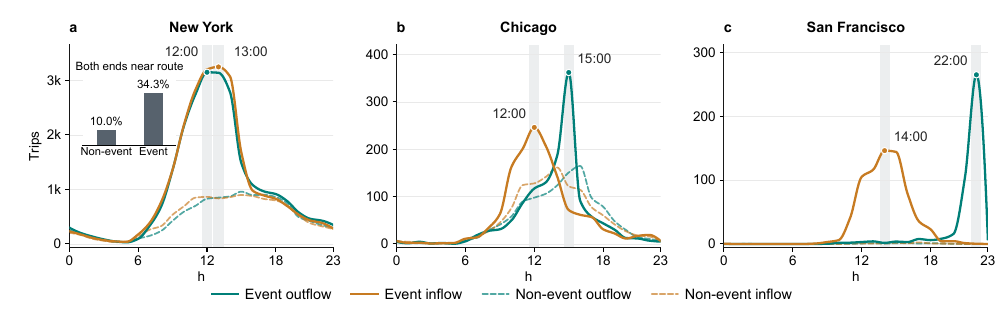}
	\captionsetup{labelsep=bar,justification=justified,singlelinecheck=false}
	\caption{\textbf{Outflow and inflow at special-event locations on event and non-event days.} Green and orange curves show trips from and to the event locations, respectively, with solid lines for event days and dashed lines for non-event days. Grey shading marks the event-day peak hours. The inset in \textbf{a} shows the share of trips starting between 12:00 and 13:00 with both endpoints within 250~m of the Summer Streets route among those with at least one endpoint in this buffer.}
	\label{fig:fig08}
\end{figure}

Figure~\ref{fig:event_space} shows the spatial components and net outflow associated with special events in New York and San Francisco (see Fig.~\ref{fig:chicago_event} for Chicago and Supplementary Table~8 for the event and non-event dates). In New York, OD connections with positive \(U_4\) values are concentrated along the Summer Streets route, connecting locations near the rest stops. On event days, areas of net inflow and outflow are distributed along the route (Fig.~\ref{fig:event_space}a--c). Trips from and to locations along the Summer Streets route both increase to nearly four times their non-event levels around midday (Fig.~\ref{fig:fig08}a). Around midday, the proportion of route-associated trips that both start and end near the Summer Streets route increases from 10.0\% on non-event days to 34.3\% on event days, indicating strengthened cycling connections between locations along the route. In contrast, OD connections with positive \(U_2\) values in San Francisco extend eastwards from the area around the temporary bike-sharing station in Golden Gate Park towards residential neighbourhoods. On event days, substantial net outflow occurs near the festival grounds, while net inflow is observed in residential areas to the east (Fig.~\ref{fig:event_space}d--f). Trips to the event location are distributed over several afternoon hours, whereas trips from the event location are concentrated within the hour following the festival (Fig.~\ref{fig:fig08}c), corresponding to the sharp nighttime peaks in \(V_2\).

In Chicago, however, the fifth mode captures two sets of OD connections with opposite flow directions associated with trips to and from the event location (Fig.~\ref{fig:chicago_event}). In the morning, OD connections with negative \(U_5\) values converge from urban neighbourhoods towards North Avenue Beach, where substantial net inflow is observed. In the afternoon, connections with positive \(U_5\) values extend from the waterfront towards inland neighbourhoods, and the viewing area exhibits net outflow.

The observed trips show corresponding changes: trips to the event location peak around midday, whereas trips from the event location peak in the afternoon at approximately five times the number of trips to the location during the same hour (Fig.~\ref{fig:fig08}b). This transition from convergence to dispersal corresponds to the change in \(V_5\) from negative to positive values, revealing how the same event location shifts from a destination to an origin as the event progresses.

\FloatBarrier
\section{Discussion}

Eigen-microstate analysis separates overlapping travel demands in five US cities into distinct spatiotemporal components. Conventional approaches rely on static network metrics~\cite{XuBeijing2023}, pre-defined time windows~\cite{Li2026Cycling} or period-specific gravity models~\cite{LUFC2026}. By contrast, our framework captures morning and evening peaks, work and leisure periods and special-event windows without prior temporal partitioning. Comparison with workplace job counts, office and residential land-use data and special-event locations and schedules yields a clear insight: collective activity rhythms continuously activate and reshape functional zones across cities.

Operational stress in employment and residential areas stems from directional flow imbalance during morning and evening peaks rather than total trip volume alone. Synchronized work schedules drive concentrated one-way flows from origins in residential areas to destinations in employment areas during morning peaks, and reverse the direction during evening peaks~\cite{LUFC2026}. Separating overall activity intensity from directional imbalance explains why equally busy areas require opposite bicycle deployment and return-space allocation strategies across the day.

During work and leisure periods, spatial flow patterns follow the local layout of leisure districts relative to residential areas~\cite{AlcornJiao2023}. In New York, where Central Park sits apart from vast residential areas, trips during leisure periods occur mostly within and between residential areas. In Chicago, where a continuous lakefront trail borders eastern residential areas, trips during leisure periods connect residential areas directly to the leisure district. Across all five cities, trips between the same origins and destinations last longer during leisure periods than during work periods, extending the duration before bicycles become available again at destinations.

Special-event windows temporarily override static office and residential land-use patterns and redefine how special-event venues function in the urban transport network~\cite{Kuo2021,Jakar2026}. During New York’s Summer Streets, closing avenues to motor traffic turns a weekday corridor linking employment and residential areas into a temporary leisure district for short-distance trips. During the Chicago Air \& Water Show, the lakefront special-event venue acts as a concentrated destination in the morning and flips into a concentrated origin in the afternoon. During San Francisco’s Outside Lands festival, gradual afternoon arrivals at the special-event venue give way to a sharp evening surge of departing trips once the event concludes.

These temporal regimes and functional zones directly inform bicycle deployment, return-space allocation and operational strategies across cities. Operators must adjust bicycle deployment and return-space allocation inversely between employment and residential areas to match morning and evening peaks. Operational strategies during leisure periods must account for both the spatial arrangement of residential areas and leisure districts and the longer trip durations between origins and destinations. During special-event windows, bicycle deployment and return-space allocation must follow special-event locations and schedules by reserving return space before arrivals and deploying bicycles before departures. Reading urban mobility through activity rhythms and directed OD connections enables planners to track how functional zones operate across time beyond static land-use data. Future work can extend this framework beyond aggregated OD matrices and linear decomposition in five US cities by incorporating trajectory data, multimodal public transport records and nonlinear interactions across diverse urban contexts.

\section*{Data availability}
Trip records for New York, Chicago, San Francisco, Boston, and Washington, DC, are publicly available from the Citi Bike System Data page (\url{https://citibikenyc.com/system-data}), the Divvy System Data page (\url{https://divvybikes.com/system-data}), the Bay Wheels System Data page (\url{https://lyftbikes.com/system-data}), the Bluebikes System Data page (\url{https://bluebikes.com/system-data}), and the Capital Bikeshare System Data page (\url{https://capitalbikeshare.com/system-data}), respectively. Section~1 of the Supplementary Information lists the sources and access links for the land-use, employment, park and event data.
\section*{Code availability}
The code supporting the findings of this study is available from the corresponding author upon reasonable request.

\section*{Acknowledgments}
This work was supported by the Yunnan Fundamental Research Projects (Grant No.~202401AT070359). We thank Yiran Xie for helpful discussions and a timely suggestion about eigen-microstate analysis.

\section*{Author contributions}
H.Z. and B.Y. conceived the study. H.Z. analysed the data, prepared the figures and wrote the original draft. B.Y. supervised the study, secured funding and revised the manuscript.
\section*{Competing interests}
The authors declare no competing interests.

\setlength{\bibsep}{6pt}
\bibliography{references}
\end{document}


{\LARGE\bfseries Supplementary Information\par}
\vspace{3pt}
{\large Hidden patterns of urban bike-sharing across cities\par}
\vspace{12pt}
\parthead{sources}{1. Data sources}
The dataset links give access to the records used in the five cities. The five trip files cover August 2025.\par\medskip
{\small
\begin{tabularx}{\linewidth}{@{}>{\raggedright\arraybackslash}p{0.54\linewidth}@{\hspace{0.035\linewidth}}>{\raggedright\arraybackslash}X@{}}
\toprule
\textbf{Dataset} & \textbf{Source and access link}\\
\midrule
\sourcegroup{Bike-sharing trips}
\platformrow{\href{https://s3.amazonaws.com/tripdata/202508-citibike-tripdata.zip}{Bike-sharing trip records, New York (August~2025)}}{Citi Bike}{https://citibikenyc.com/system-data}
\platformrow{\href{https://s3.amazonaws.com/capitalbikeshare-data/202508-capitalbikeshare-tripdata.zip}{Bike-sharing trip records, Washington, DC (August~2025)}}{Capital Bikeshare}{https://capitalbikeshare.com/system-data}
\platformrow{\href{https://s3.amazonaws.com/hubway-data/202508-bluebikes-tripdata.zip}{Bike-sharing trip records, Boston (August~2025)}}{Bluebikes}{https://bluebikes.com/system-data}
\platformrow{\href{https://s3.amazonaws.com/divvy-tripdata/202508-divvy-tripdata.zip}{Bike-sharing trip records, Chicago (August~2025)}}{Divvy}{https://divvybikes.com/system-data}
\platformrow{\href{https://s3.amazonaws.com/baywheels-data/202508-baywheels-tripdata.csv.zip}{Bike-sharing trip records, San Francisco (August~2025)}}{Bay Wheels (Lyft)}{https://lyftbikes.com/system-data}
\midrule
\sourcegroup{Land use and employment}
\platformrow{Land use, New York (PLUTO 26v2)}{NYC Open Data}{https://data.cityofnewyork.us/d/64uk-42ks}
\platformrow{Tax lot boundaries, New York (MapPLUTO 26v2)}{NYC Department of City Planning}{https://www.nyc.gov/site/planning/data-maps/open-data/dwn-pluto-mappluto.page}
\platformrow{Existing Land Use, Washington, DC}{Open Data DC}{https://opendata.dc.gov/datasets/4dbc33ec9ee44e2092f23ea072501533_4}
\platformrow{Property assessment parcels, Boston (FY2026)}{City of Boston GIS}{https://gisportal.boston.gov/arcgis/rest/services/Assessing/PROPERTY_ASSESSMENT_PARCEL_JOIN_FY26/FeatureServer/0}
\platformrow{Municipal tax parcels, Greater Boston (FY2024--2027)}{MassGIS}{https://www.mass.gov/info-details/massgis-data-property-tax-parcels}
\platformrow{Land Use Inventory, Chicago (2023)}{Chicago Metropolitan Agency for Planning Data Hub}{https://datahub.cmap.illinois.gov/maps/1022fd982a5b4b51a9cecb20ea6c2a29/about}
\platformrow{Land Use Database, San Francisco (March 2023, with 2020 commercial attributes)}{DataSF}{https://data.sf.gov/d/fdfd-xptc}
\platformrow{Workplace jobs, all five cities (2023 LODES 8, WAC, JT00/S000)}{US Census Bureau, LEHD}{https://lehd.ces.census.gov/data/lodes/LODES8/}
\midrule
\sourcegroup{Parks and public open spaces (2026 boundary files)}
\platformrow{Parks Properties, New York}{NYC Open Data}{https://data.cityofnewyork.us/d/enfh-gkve}
\platformrow{National Parks, Washington, DC}{DC GIS}{https://maps2.dcgis.dc.gov/dcgis/rest/services/DCGIS_DATA/Recreation_WebMercator/MapServer/10}
\platformrow{EGIS Park, Boston}{City of Boston GIS (ArcGIS Online)}{https://www.arcgis.com/home/item.html?id=226482699b3a425fa6f2f8c67295b1da}
\platformrow{Park District Boundaries, Chicago}{Chicago Park District (ArcGIS Online)}{https://www.arcgis.com/home/item.html?id=3ca7adf16c7f4867a41d4d8e83863c63}
\platformrow{RPD Parks, San Francisco}{DataSF}{https://data.sf.gov/d/3nje-yn2u}
\midrule
\sourcegroup{Event sites and schedules (August 2025)}
\platformrow{Summer Streets route and dates, New York}{NYC Department of Transportation}{https://www.nyc.gov/html/dot/html/pr2025/summer-streets-queens-and-staten-island.shtml}
\platformrow{Lollapalooza site and dates, Chicago}{Lollapalooza official ticket listing}{https://lollapalooza.frontgatetickets.com/event/ngnj54fe3h0nm39p}
\platformrow{Air \& Water Show site and dates, Chicago}{City of Chicago, Department of Cultural Affairs and Special Events}{https://www.chicago.gov/city/en/depts/dca/provdrs/chicago_festivals/news/2025/march/2025.html}
\platformrow{Dates of Outside Lands and the Dead \& Company and Zach Bryan concerts, San Francisco}{San Francisco Municipal Transportation Agency}{https://www.sfmta.com/outside-lands-and-golden-gate-park-concerts-transportation-information}
\platformrow{Outside Lands festival hours, San Francisco}{San Francisco Municipal Transportation Agency}{https://www.sfmta.com/reports/outside-lands-fri-aug-8-sun-aug-10}
\midrule
\sourcegroup{Basemaps}
\platformrow{Street map}{OpenStreetMap}{https://www.openstreetmap.org/copyright}
\platformrow{World Light Gray Base}{Esri ArcGIS}{https://server.arcgisonline.com/ArcGIS/rest/services/Canvas/World_Light_Gray_Base/MapServer}
\bottomrule
\end{tabularx}
}
\clearpage
\parthead{spectra}{2. Mode weights and first-mode connections}
\guide{Supplementary Fig.~1 shows how mode weight varies across the full spectrum in each city. Supplementary Table~1 gives the shares of connections and trips represented by the first-mode core.}
\fig[0.88]{1}{m1_spectrum_all_744.pdf}{Mode weights across the full spectrum in five cities}{The logarithmic vertical axis shows each mode's percentage of the total weight. The curves represent New York (NYC), Washington, DC (DC), Boston, Chicago and San Francisco (SF).}
\bigskip
\begin{minipage}{\linewidth}
\tabletitle{1}{Shares of active connections and monthly trips accounted for by the first-mode core}
{\small\begin{tabular*}{\linewidth}{@{\extracolsep{\fill}}lrrr@{}}
\toprule
City & \shortstack[r]{Active OD connections\\in the core (\%)} & \shortstack[r]{Monthly trips\\on the core (\%)} & \shortstack[r]{Core connections active\\on all 31 days (\%)}\\
\midrule
New York & 0.97 & 35.6 & 100.0 \\
Washington, DC & 2.13 & 39.9 & 100.0 \\
Boston & 1.36 & 35.7 & 100.0 \\
Chicago & 0.88 & 32.4 & 99.5 \\
San Francisco & 2.98 & 38.1 & 96.9 \\
\bottomrule
\end{tabular*}}
\note{Active connections had at least one trip in August 2025. The core is the smallest set of active directed OD connections, ranked by their first-mode spatial loading, that accounts for at least 80\% of the sum of squared loadings. The three denominators are all active connections, all retained trips and all core connections in each city, respectively.}
\end{minipage}\par

\clearpage
\parthead{m2}{3. Morning and evening peaks}
\guide{Supplementary Fig.~2 shows morning and evening bike-sharing connections in Washington, DC alongside net outflow, land use and workplace jobs.}
{\centering \includegraphics[width=0.94\linewidth]{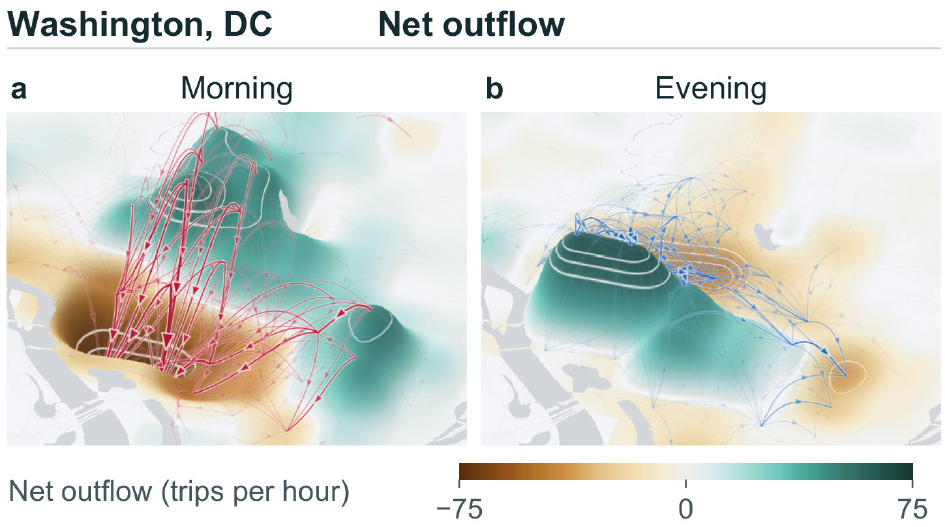}\par}\vspace{3pt}
\fig[0.94]{2}{m2_dc_city_boundary_land_jobs.pdf}{Morning and evening connections in Washington, DC}{\textbf{a, b,} Mean hourly net outflow on the 21 weekdays in August 2025. Morning (07:00--10:00) is on the left and evening (17:00--20:00) on the right. Ochre indicates net inflow and teal net outflow. \textbf{c, d,} Land use. \textbf{e, f,} Workplace jobs per 1-km grid cell. The red morning connections have $U_2>0$ and the blue evening connections have $U_2<0$. Insets give weighted means at origins and destinations for office and residential shares (\%) and workplace jobs (thousands).}

\clearpage
\guide{Supplementary Fig.~3 shows morning and evening bike-sharing connections in Boston alongside net outflow, land use and workplace jobs.}
{\centering \includegraphics[width=0.94\linewidth]{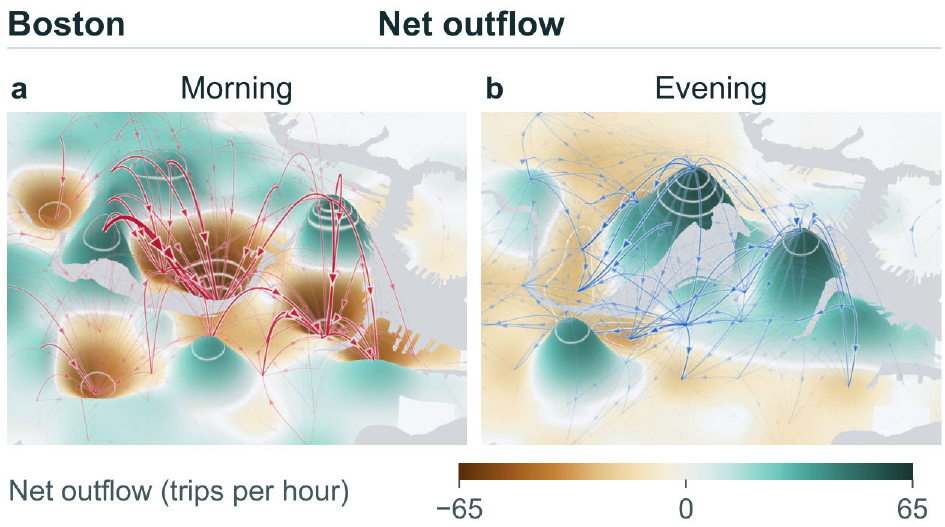}\par}\vspace{3pt}
\fig[0.94]{3}{m2_boston_core_land_jobs.pdf}{Morning and evening connections in Boston}{\textbf{a, b,} Mean hourly net outflow on the 21 weekdays in August 2025. Morning (07:00--10:00) is on the left and evening (17:00--20:00) on the right. Ochre indicates net inflow and teal net outflow. \textbf{c, d,} Land use. \textbf{e, f,} Workplace jobs per 1-km grid cell. The red morning connections have $U_2>0$ and the blue evening connections have $U_2<0$. Insets give weighted means at origins and destinations for office and residential shares (\%) and workplace jobs (thousands).}

\clearpage
\guide{Supplementary Fig.~4 shows morning and evening bike-sharing connections in Chicago alongside net outflow, land use and workplace jobs.}
{\centering \includegraphics[width=0.94\linewidth]{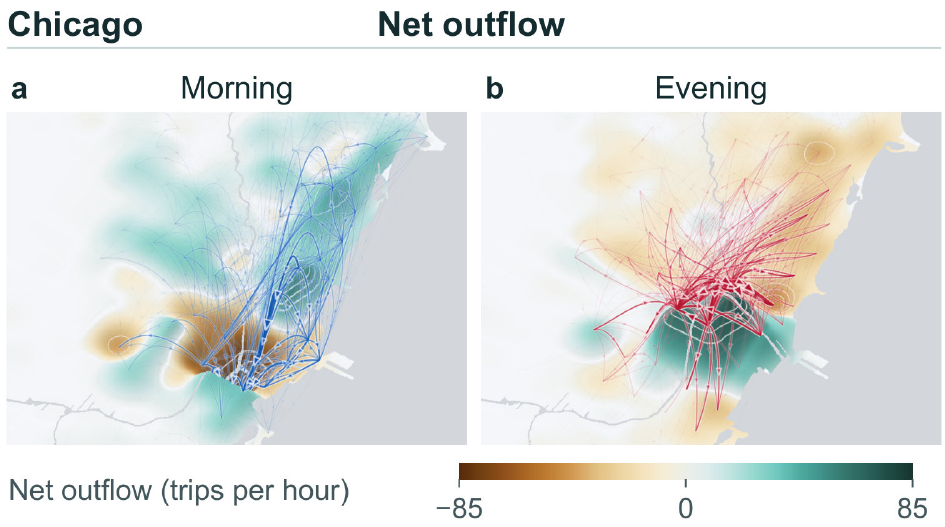}\par}\vspace{3pt}
\fig[0.94]{4}{m2_chicago_land_jobs.pdf}{Morning and evening connections in Chicago}{\textbf{a, b,} Mean hourly net outflow on the 21 weekdays in August 2025. Morning (07:00--10:00) is on the left and evening (17:00--20:00) on the right. Ochre indicates net inflow and teal net outflow. \textbf{c, d,} Land use. \textbf{e, f,} Workplace jobs per 1-km grid cell. The blue morning connections have $U_3<0$ and the red evening connections have $U_3>0$. Insets give weighted means at origins and destinations for office and residential shares (\%) and workplace jobs (thousands).}

\clearpage
\guide{Supplementary Fig.~5 shows morning and evening bike-sharing connections in San Francisco alongside net outflow, land use and workplace jobs.}
{\centering \includegraphics[width=0.94\linewidth]{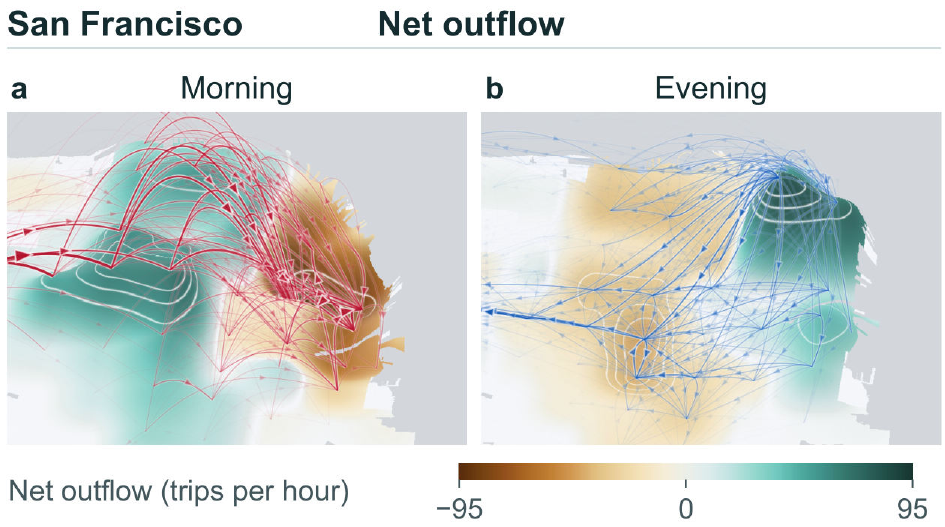}\par}\vspace{3pt}
\fig[0.94]{5}{m2_bay_sf_land_jobs.pdf}{Morning and evening connections in San Francisco}{\textbf{a, b,} Mean hourly net outflow on the 21 weekdays in August 2025. Morning (07:00--10:00) is on the left and evening (17:00--20:00) on the right. Ochre indicates net inflow and teal net outflow. \textbf{c, d,} Land use. \textbf{e, f,} Workplace jobs per 1-km grid cell. The red morning connections have $U_3>0$ and the blue evening connections have $U_3<0$. Insets give weighted means at origins and destinations for office and residential shares (\%) and workplace jobs (thousands).}
\clearpage
\begin{minipage}{\linewidth}
\guide{Supplementary Table~2 compares land use and workplace jobs at origins and destinations. Supplementary Table~3 compares trip duration and straight-line distance for the morning and evening connections.}
\tabletitle{2}{Office and residential shares and workplace jobs at the origins and destinations of morning- and evening-associated connections}
{\small\setlength{\tabcolsep}{3pt}\begin{tabular*}{\linewidth}{@{\extracolsep{\fill}}llrrrrrr@{}}
\toprule
 & & \multicolumn{2}{c}{Office (\%)} & \multicolumn{2}{c}{Residential (\%)} & \multicolumn{2}{c}{Jobs (thousands)}\\
\cmidrule(lr){3-4}\cmidrule(lr){5-6}\cmidrule(l){7-8}
City & OD group & Origin & Destination & Origin & Destination & Origin & Destination\\
\midrule
New York & Morning & 25.4 & 54.8 & 54.8 & 29.4 & 69.0 & 172.5 \\
 & Evening & 28.1 & 8.6 & 51.2 & 70.2 & 77.3 & 23.4 \\
Washington, DC & Morning & 16.8 & 39.5 & 44.2 & 11.4 & 23.9 & 48.6 \\
 & Evening & 28.9 & 7.9 & 26.0 & 52.2 & 35.5 & 12.1 \\
Boston & Morning & 4.6 & 16.9 & 27.0 & 11.1 & 13.9 & 54.6 \\
 & Evening & 12.1 & 3.5 & 16.6 & 29.3 & 42.5 & 12.2 \\
Chicago & Morning & 3.4 & 15.4 & 24.4 & 13.1 & 21.0 & 115.1 \\
 & Evening & 21.9 & 5.1 & 10.5 & 29.1 & 153.3 & 20.9 \\
San Francisco & Morning & 19.7 & 42.7 & 62.4 & 35.4 & 8.2 & 56.1 \\
 & Evening & 36.7 & 19.3 & 39.4 & 60.2 & 40.8 & 9.6 \\
\bottomrule
\end{tabular*}}
\note{Endpoint averages are weighted by the squared spatial loading of each directed connection within its OD group. Office and residential shares refer to recorded floor area in New York and San Francisco and valid mapped land area in the other three cities. In city order, the morning ratios of destination to origin workplace jobs are 2.5, 2.0, 3.9, 5.5 and 6.8. The evening ratios of origin to destination workplace jobs are 3.3, 2.9, 3.5, 7.3 and 4.2. Ratios use unrounded counts.}
\end{minipage}\par

\bigskip
\begin{minipage}{\linewidth}
\tabletitle{3}{Rental duration and distance on morning- and evening-associated connections}
{\small\begin{tabular*}{\linewidth}{@{\extracolsep{\fill}}lrrrr@{}}
\toprule
 & \multicolumn{2}{c}{Rental duration (min)} & \multicolumn{2}{c}{OD distance (km)} \\
\cmidrule(lr){2-3}\cmidrule(l){4-5}
City & Morning & Evening & Morning & Evening \\
\midrule
New York & 8.4 & 10.2 & 1.50 & 1.64 \\
Washington, DC & 9.6 & 10.1 & 1.79 & 1.47 \\
Boston & 8.8 & 12.1 & 1.49 & 1.52 \\
Chicago & 10.2 & 11.6 & 1.87 & 2.00 \\
San Francisco & 11.2 & 10.4 & 2.37 & 1.89 \\
\bottomrule
\end{tabular*}}
\note{Each group contains the connections accounting for at least 80\% of the squared loadings of the corresponding sign. Means use trips departing at 07:00--10:00 on morning-associated connections and 17:00--20:00 on evening-associated connections across all 21 weekdays. OD distance is the straight-line distance between recorded endpoints.}
\end{minipage}\par

\clearpage
\parthead{m3}{4. Work and leisure}
\guide{Supplementary Fig.~6 shows where weekday- and weekend-associated connections run in Washington, DC, Boston and San Francisco. Each row compares the two groups with net outflow and land use in that city.}
\fig{6}{unified_m3_maps.pdf}{Spatial components and net outflow associated with weekday and weekend bike-sharing in Washington, DC, Boston and San Francisco}{Rows show Washington, DC (\textbf{a--d}), Boston (\textbf{e--h}) and San Francisco (\textbf{i--l}). The first two columns show directed connections over mean hourly net outflow on weekdays and weekends, respectively, for trips departing between 07:00 and 22:00 local time in August 2025. Ochre and teal indicate net inflow and net outflow, respectively, on a common scale within each city. The last two columns show the same connections over office, residential and park areas. Red and blue arrows mark positive and negative spatial loadings, respectively, of $U_3$ in Washington, DC and Boston and $U_5$ in San Francisco.}
\clearpage
\begin{minipage}{\linewidth}
\guide{Supplementary Table~4 shows the land-use shares at OD endpoints and the weekend change in residential and park-related trips. Supplementary Table~5 separates the change in trips by whether the origin, destination or both were near a selected open space.}
\tabletitle{4}{Land use at OD endpoints and weekend changes in daily trips}
{\small\setlength{\tabcolsep}{3pt}\begin{tabular*}{\linewidth}{@{\extracolsep{\fill}}lrrrrrr@{}}
\toprule
 & \multicolumn{2}{c}{Office (\%)} & \multicolumn{2}{c}{Residential (\%)} & \multicolumn{2}{c}{Change (trips/day)}\\
\cmidrule(lr){2-3}\cmidrule(lr){4-5}\cmidrule(l){6-7}
City & Weekday & Weekend & Weekday & Weekend & Residential & Parks\\
\midrule
New York & 46.9 & 22.3 & 34.8 & 57.2 & +9,277 & +3,066 \\
Washington, DC & 30.8 & 8.3 & 24.3 & 46.9 & +241 & +327 \\
Boston & 14.0 & 4.3 & 13.5 & 26.5 & +142 & +213 \\
Chicago & 16.3 & 2.1 & 15.4 & 20.3 & +48 & +3,710 \\
San Francisco & 30.7 & 19.1 & 50.0 & 58.8 & +417 & +535 \\
\bottomrule
\end{tabular*}}
\note{Weekday and weekend refer to the two OD groups. Office and residential shares are weighted by each connection's squared spatial loading within its group and averaged across origins and destinations. Shares use recorded floor area in New York and San Francisco and valid mapped land area elsewhere. The last two columns give weekend minus weekday mean daily trips on weekend-associated connections for departures from 07:00 to 22:00 on all August dates. Residential trips connect two grid cells with residential shares above 50\% at both ends, with both endpoints outside the 17 selected open spaces and their 150-m buffers. Park trips have at least one endpoint in a selected open space or its buffer.}
\end{minipage}\par

\bigskip
\begin{minipage}{\linewidth}
\tabletitle{5}{Weekend changes in daily trips by proximity to selected open spaces}
{\small\begin{tabular*}{\linewidth}{@{\extracolsep{\fill}}llrrrr@{}}
\toprule
 &  & \multicolumn{2}{c}{Origin outside} & \multicolumn{2}{c}{Origin in open space} \\
\cmidrule(lr){3-4}\cmidrule(l){5-6}
City & OD group & To outside & To open space & To outside & To open space \\
\midrule
New York & Weekday & $-13{,}047$ & $-209$ & $-374$ & $+32$ \\
 & Weekend & $+12{,}130$ & $+1{,}096$ & $+1{,}181$ & $+789$ \\
Washington, DC & Weekday & $-1{,}995$ & $-9$ & $-24$ & $+21$ \\
 & Weekend & $+1{,}116$ & $+137$ & $+126$ & $+63$ \\
Boston & Weekday & $-2{,}382$ & $+10$ & $-2$ & $-2$ \\
 & Weekend & $+924$ & $+126$ & $+85$ & $+1$ \\
Chicago & Weekday & $-2{,}814$ & $-14$ & $-38$ & $+3$ \\
 & Weekend & $+1{,}069$ & $+1{,}257$ & $+1{,}242$ & $+1{,}210$ \\
San Francisco & Weekday & $-1{,}972$ & $+159$ & $+73$ & $+116$ \\
 & Weekend & $-907$ & $+228$ & $+170$ & $+137$ \\
\bottomrule
\end{tabular*}}
\note{Values are weekend minus weekday mean daily trips for all connections on each side of the mode, using departures between 07:00 and 22:00 on all August dates. Origins and destinations are classified separately. An endpoint is counted as being in open space if it lies within one of the 17 selected boundaries or its 150-m buffer. Each change is rounded to the nearest trip.}
\end{minipage}\par

\clearpage
\begin{minipage}{\linewidth}
\guide{Supplementary Table~6 shows mean duration and distance for all trips in each OD group. Supplementary Table~7 compares weekdays and weekends on the same connections, holding the weight of each connection fixed.}
\tabletitle{6}{Rental duration and distance on weekdays and weekends}
{\small\begin{tabular*}{\linewidth}{@{\extracolsep{\fill}}llrrrr@{}}
\toprule
 &  & \multicolumn{2}{c}{Rental duration (min)} & \multicolumn{2}{c}{OD distance (km)} \\
\cmidrule(lr){3-4}\cmidrule(l){5-6}
City & OD group & Weekdays & Weekends & Weekdays & Weekends \\
\midrule
New York & Weekday & 9.0 & 11.5 & 1.36 & 1.36 \\
 & Weekend & 10.7 & 15.4 & 1.66 & 1.96 \\
Washington, DC & Weekday & 10.2 & 13.7 & 1.45 & 1.35 \\
 & Weekend & 8.5 & 9.6 & 1.31 & 1.35 \\
Boston & Weekday & 12.1 & 16.3 & 1.60 & 1.54 \\
 & Weekend & 12.5 & 15.7 & 1.52 & 1.61 \\
Chicago & Weekday & 8.6 & 11.9 & 1.34 & 1.32 \\
 & Weekend & 15.2 & 19.0 & 1.81 & 1.89 \\
San Francisco & Weekday & 9.4 & 15.0 & 1.59 & 2.19 \\
 & Weekend & 9.8 & 12.6 & 1.63 & 1.72 \\
\bottomrule
\end{tabular*}}
\note{Weekday- and weekend-associated OD groups each account for at least 80\% of the squared loadings on the corresponding side of the mode. Means use trips departing between 07:00 and 22:00 on all August dates. Each observed trip contributes equally. OD distance is the straight-line distance between recorded endpoints.}
\end{minipage}\par

\bigskip
\begin{minipage}{\linewidth}
\tabletitle{7}{Weekend changes in rental duration and distance on the same connections}
{\small\begin{tabular*}{\linewidth}{@{\extracolsep{\fill}}llrr@{}}
\toprule
City & OD group & Rental duration (min) & OD distance (m) \\
\midrule
New York & Weekday & $+2.40$ & $+5.9$ \\
 & Weekend & $+2.48$ & $+14.5$ \\
Washington, DC & Weekday & $+3.03$ & $-11.8$ \\
 & Weekend & $+1.56$ & $+1.2$ \\
Boston & Weekday & $+3.57$ & $-7.0$ \\
 & Weekend & $+2.70$ & $-5.2$ \\
Chicago & Weekday & $+3.62$ & $+6.0$ \\
 & Weekend & $+2.41$ & $+6.0$ \\
San Francisco & Weekday & $+3.10$ & $-18.4$ \\
 & Weekend & $+2.04$ & $-6.0$ \\
\bottomrule
\end{tabular*}}
\note{Values are weekend minus weekday means for trips departing between 07:00 and 22:00 on all August dates. Within each OD group, only connections used on both day types are included. Each connection receives the same weight in both means, proportional to its pooled trip count.}
\end{minipage}\par

\bigskip
\begin{minipage}{\linewidth}
\parthead{m4}{5. Special events}
\guide{Supplementary Table~8 lists the event and comparison dates used for the maps in Figs.~13 and~14 and the hourly trip counts in Fig.~15 of the main text.}
\tabletitle{8}{Event and non-event dates for the spatial maps and site counts}
{\small\setlength{\tabcolsep}{3pt}\begin{tabularx}{\linewidth}{@{}>{\raggedright\arraybackslash}Xlll l@{}}
\toprule
Site & Event dates & Non-event dates & Mode side & Mapped hour\\
\midrule
Summer Streets, New York & 2, 9, 16 & 23, 30 & $U_4>0$ & 12:00--13:00\\
Air \& Water Show, Chicago & 16, 17 & 9, 10, 23, 24 & $U_5<0$ & 11:00--12:00\\
Air \& Water Show, Chicago & 16, 17 & 9, 10, 23, 24 & $U_5>0$ & 15:00--16:00\\
Outside Lands, San Francisco & 8--10 & \shortstack[l]{16--17, 22--24,\\29--31} & $U_2>0$ & 22:00--23:00\\
\bottomrule
\end{tabularx}}
\note{All dates are in August 2025 and all times are local. Fig.~15 of the main text counts rentals by pickup hour and returns by drop-off hour over the full day. New York comparisons use Saturdays. In San Francisco, Friday, Saturday and Sunday each receive one-third of the weight in both groups.}
\end{minipage}